\documentclass[a4paper,fleqn,twocolumn,num-names,sort&compress]{cas-dc}

\def\tsc#1{\csdef{#1}{\textsc{\lowercase{#1}}\xspace}}
\tsc{WGM}
\tsc{QE}

\usepackage[english]{babel}
\usepackage{amsmath, amssymb, amsfonts} 
\usepackage{algorithmic} 
\usepackage{textcomp} 
\usepackage{multirow}
\usepackage{makecell}
\usepackage{graphicx}
\usepackage{subcaption}

\usepackage{booktabs} 
\usepackage{caption} 
\usepackage[colorinlistoftodos]{todonotes} 
\usepackage{comment}
\usepackage[nolist]{acronym}
\usepackage{longtable}
\usepackage{placeins}
\usepackage{enumitem}

\usepackage{xurl}
\usepackage{cleveref}

\begin{acronym}[Derp]
	\acro{dns}[DNS]{Domain Name System}
	\acro{bgp}[BGP]{Border Gateway Protocol}
	\acro{ntp}[NTP]{Network Time Protocol}
	\acro{vnf}[VNF]{Virtual Network Function}
	\acro{os}[OS]{Operating System}
	\acro{sdn}[SDN]{Software Defined Network}
	\acro{gsrg}[GSRG]{General Shared Risk Group}
	\acro{srrg}[SRRG]{Shared Risk Resource Group}
	\acro{srlg}[SRLG]{Shared Risk Link Group}
	\acro{srng}[SRNG]{Shared Risk Node Group}
	\acro{psrlg}[PSRLG]{Probabilistic Shared Risk Link Group}
	\acro{psrng}[PSRNG]{Probabilistic Shared Risk Node Group}
	\acro{psrrg}[PSRRG]{Probabilistic Shared Risk Resource Group}
	\acro{sla}[SLA]{Service Level Agreements}
	\acro{df}[DF]{Disaster Failures}
	\acro{cdn}[CDN]{Content Delivery Network}
	\acro{ca}[CA]{Certificate Authority}
	\acro{dhcp}[DHCP]{Dynamic Host Configuration Protocol}
	\acro{ssh}[SSH]{Secure Shell }
	\acro{pki}[PKI]{Public Key Infrastructure}
	\acro{tls}[TLS]{Transport Layer Security}
	\acro{cve}[CVE]{Common Vulnerabilities and Exposures}
	\acro{vm}[VM]{Virtual Machine}
	\acro{wdm}[WDM]{Wavelength Division Multiplexing}
	\acro{iaas}[IaaS]{Infrastructure as a Service}
	\acro{paas}[PaaS]{Platform as a Service}
	\acro{saas}[SaaS]{Software as a Service}
	\acro{as}[AS]{Autonomous System}
	\acro{ssl}[SSL]{Secure Sockets Layer}
	\acro{ccf}[CCF]{Common Cause Failure}
	\acro{fmea}[FMEA]{Failure Modes and Effects Analysis}
	\acro{fca}[FCA]{Formal Concept Analysis}
	\acro{ip}[IP]{Internet Protocol}
	\acro{ocsp}[OCSP]{Online Certificate Status Protocol}
	\acro{crl}[CRL]{Certificate Revocation List}
	\acro{om}[O\&M]{Operations and Maintenance}
	\acro{ma}[M\&A]{Merger and Acquisition}
	\acro{ups}[UPS]{Uninterruptable Power Supply}
	\acro{fcc}[FCC]{Federal Communication Commission}
	\acro{cmdb}[CMDB]{Configuration Management Data Base}
	\acro{nist}[NIST]{National Institute of Standards and Technology}
\end{acronym}

\begin{document}
\let\WriteBookmarks\relax
\def\floatpagepagefraction{1}
\def\textpagefraction{.001}

\ExplSyntaxOn
\keys_set:nn { stm / mktitle } { nologo }
\ExplSyntaxOff

\shorttitle{}    

\shortauthors{}  

\title [mode = title]{Sharing Risk, Not Fate: A Systematization of Knowledge on Shared Risk in Communication Networks}

\author[1]{Jonas Schoenen}[type=editor,
orcid=0009-0007-6369-5136]

\cormark[1]
\ead{jonas.schoenen@kom.tu-darmstadt.de}

\affiliation[1]{organization={Communication Networks Lab (KOM), Technical University of Darmstadt},
            addressline={Rundeturmstraße 10}, 
            city={Darmstadt},
            postcode={64283}, 
            country={Germany}}

\author[1]{Tobias Meuser}[orcid=0000-0002-2008-5932]

\ead{tobias.meuser@kom.tu-darmstadt.de}

\author[2]{Michael Menth}[orcid=0000-0002-3216-1015]

\ead{menth@uni-tuebingen.de}

\affiliation[2]{organization={Chair of Communication Networks, University of Tuebingen},
            addressline={Sand 13}, 
            city={Tuebingen},
            postcode={72076}, 
            country={Germany}}

\author[1]{Björn Scheuermann}[orcid=0000-0002-1133-1775]

\ead{scheuermann@kom.tu-darmstadt.de}

\cortext[1]{Corresponding author}


\begin{abstract}
The reliability and resilience of communication networks have become increasingly important as they are integrated more deeply into our lives.
As they are frequently classified as critical infrastructure, various resilience strategies have been proposed and implemented, with redundancy being the most commonly adopted approach.
Yet, incidents like the 2025 AWS US-East-1 outage illustrate that (redundant) components may share properties or dependencies that make them susceptible to correlated failures.
Understanding and identifying reasons for such shared risks is therefore essential for effective network resilience planning.

By generalizing the notion of shared risk groups beyond physical resources, we introduce a novel taxonomy of risks that includes geography, properties, dependencies, and non-technical aspects.
We analyze large-scale outages to demonstrate how our taxonomy can aid in understanding correlated outages and their underlying mechanisms.
Through a survey of existing mitigation techniques for correlated failures, we highlight countermeasures and potential research gaps.
Our synthesis highlights differences in research coverage, particularly between extensively studied geographical risks and less explored property- and dependency-based risks. 

\end{abstract}


\maketitle

\section{Introduction}

Communication networks have become fundamental to nearly every aspect of today's life, including business operations, governments, and even the operation of critical infrastructures.
Consequently, communication networks are often classified as critical infrastructure themselves.
As an acknowledgment of their criticality, various governments regulated these networks to be highly available and resilient.
Examples of such laws and regulations include the CER \cite{ref:cer} and NIS2 \cite{ref:nis-2} regulation of the European Union \cite{ref:nis-2} and the KRITIS Act of the Federal Republic of Germany \cite{ref:kritis}.

According to Sterbenz et al. \cite{sterbenz-2010}, resilience is defined as the ability of a system to provide and maintain an acceptable level of service in the face of various challenges. 
Resilience is often achieved by decreasing the attack surface and increasing the robustness of individual or multiple components, for example, by means of redundancy or fast failovers~\cite{ref:khaloopour-2024}.
Recent examples of large-scale, high-profile outages demonstrate that solely improving robustness at the component level, neglecting their interdependence, is insufficient for resilient communication networks.
Moreover, redundancy and fast failover can fail when backup components fail for the same reason as the primary component.
The faulty update of CrowdStrike's Falcon Sensor software on July 19, 2024, which was called "the largest outage in IT history" by \cite{ref:crowdestrike-2024}, grounding airplanes and halting hospital operations, is one such example. Another example is the AWS US-East-1 outage on October 20, 2025, which disrupted roughly 2,000 companies \cite{ref:aws-us-east-1-2025}. 

These outages reveal a common fault pattern of such large-scale outages of communication networks.
A shared trait (running CrowdStrike's Falcon software, respectively running in AWS US-EAST-1) led to the simultaneous failure of the main and backup systems, drastically reducing the benefits of redundant backup components.
In reliability engineering, the concept of such multiple failures caused by a common reason is called \acf{ccf}~\cite{mosleh-1998}. 

In reliability engineering, multiple diverse approaches are utilized to proactively improve resilience and prevent failures through systematic planning.
Approaches such as Fault Tree Analysis \cite{ref:FTA}, Stochastic Activity Networks \cite{ref:sanders-2001}, and Timed Failure Propagation Graphs \cite{ref:abdelwahed-2009} construct formal system models from which interdependencies of components can be derived. 
These systems can then be used to predict possible \acf{ccf} and proactively take measures against them and their underlying interdependencies.
While formal models tailored to communication networks exist~\cite{ref:nencioni-2017, ref:heegaard-2009}, the research focus is on frameworks reacting to adversarial conditions. The best-known example is an axiomatic resilience framework called $D^2R^2+DR$ that builds upon fundamental statements about prerequisites, trade-offs, enablers, and behaviors of resilience (strategies) in communication networks \cite{sterbenz-2010, sterbenz-2013, ref:Smith, hutchison-2018}.

Existing taxonomies, as surveyed by Aceto et al. \cite{ref:aceto-2018}, are either cause- or consequence-based. However, they are not suited to describe the driving and enabling factors behind correlated outages.

Due to the frequency of large-scale communication network outages caused by common traits, we argue that \ac{ccf} must be considered when planning and operating communication networks.
By generalizing existing notions of geography-based shared risks, such as \ac{srlg} and \ac{srng}, and embedding these concepts within the concept of \ac{gsrg}, we propose a unified taxonomy of shared risk.
By treating system properties as potential (shared) enablers of outages and as potential sources of \ac{ccf}, we aim to anticipate and mitigate potential future failures.

Our contributions are as follows:
\begin{itemize}[noitemsep]
    \item A novel unified taxonomy of shared risk in communication networks that generalizes the existing concepts of \ac{srlg} and \ac{srng} beyond \textit{geography-based risks} by including \textit{property-based risks}, \textit{dependency-based risks}, and \textit{non-technical risks},
    \item An analysis of large real-world, shared-risk-enabled outages, highlighting the outage and correlation mechanisms, 
    \item And a survey of existing mitigation techniques against correlated failures categorized by risk types.
\end{itemize}

\FloatBarrier
\section{Towards Understanding Correlated Network Risks}\label{sec:taxonomy}

Previous taxonomies, as surveyed by Aceto et al. \cite{ref:aceto-2018}, are either cause-based or consequence-based. Among the cause-based taxonomies are \cite{ref:kuhn-1997, ref:aceto-2018, ref:markopoulou-2008, ref:cetinkaya-2013}. Typical dimensions of classification are origin (human, natural, technical), intentionality (accidental, intentional), disruption type, maintenance/unscheduled, and single/multiple failures. Consequence-based approaches separate single-com\-po\-nent failures from structural, dynamic, and epistemic multi-component failures  \cite{ref:cholda-2013}. \c{C}etinkaya et al. \cite{ref:cetinkaya-2013} present a broad taxonomy that, besides cause-based aspects, also covers consequences. In contrast, the taxonomy presented in this section is centered around risks as an enabling factor of outages. 
This allows us to analyze, understand, and describe reasons for correlation in component failures, something previous taxonomies are not capable of. 

\subsection{Terminology}

\begin{figure}
	\includegraphics[width=\linewidth]{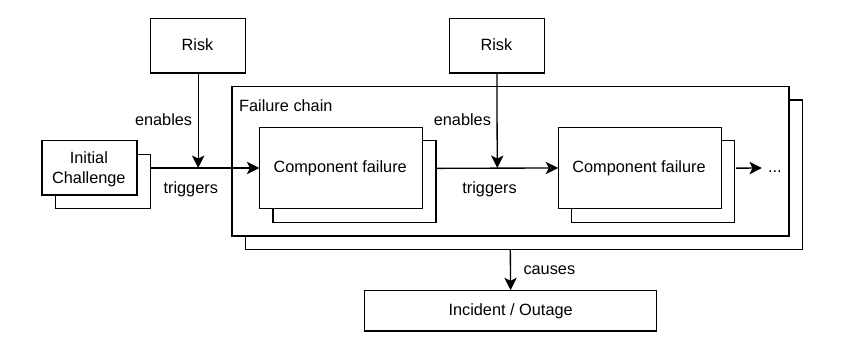}
	\caption{Terminology used to describe network incidents.}
	\label{fig:terminology}
\end{figure}

We start by defining some important terms and explaining how outages occur. \autoref{fig:terminology} visualizes the used terminology.

\paragraph{Incidents and Outages}

In parallel with cybersecurity, we call every instance in which a system's service state deviates from its normal operation a \textit{resilience incident}, or, for short, an \textit{incident}. If the provided service fails entirely, the term \textit{outage} is also used. 

\paragraph{Components and Failures}

We call the fundamental building blocks of a system \textit{components}.
A component is a distinct entity in the network and can either be a physical device, such as a router, switch, cable, or a piece of software that provides a specific network function.
A component has a set of properties, such as vendor, location, and \ac{os}, which can be shared with others. If one component fails, we call this a \textit{component failure}. If multiple components fail due to a common cause (\ac{ccf}), we call this a \textit{failure group}.

\paragraph{Risks and Challenges}

For a component to fail, two requirements must be met: First, a \textit{risk} must be present, which we define, in accordance with the literature on geographic failures (e.g., \cite{hu-2003}), as a persistent incident-enabling condition. Risks can be derived from the component's properties. All risks associated with a single component form that component's \textit{risk profile}. The second requirement is the occurrence of a \textit{challenge}, which, in accordance with \cite{ref:cetinkaya-2013, sterbenz-2010}, is defined as an event that can trigger an incident. This definition is similar to the distinction between a vulnerability and a threat in cybersecurity, but is explicitly broader, encompassing these concepts and extending to all factors that may affect the network's service state.

\paragraph{General Shared Risk Groups}

Risks can be shared among multiple components, such as shared properties. A shared risk makes a simultaneous failure of these components likely if they are exposed to the same challenge. We call a group of components that share a common risk a \textit{\ac{gsrg}}, generalizing the term \ac{srrg}, which is used to describe link and node groups in geographic proximity \cite{ref:datta-2004}. While the term \ac{srng} was also used to describe shared risk arising from running the same software \cite{ref:pietro-2019}, the term \ac{gsrg} encompasses a broader concept and covers all types of shared risk between multiple components.

\paragraph{Failure chains}

The presence of shared risk enables failure groups, which in turn pose a challenge to other groups of components that might fail. We call such a chain of failures a \textit{failure chain}. A failure chain is initially caused by an \textit{Initial challenge}. Multiple, simultaneous, unrelated challenges may occur. This can lead to multiple simultaneous failure chains. 

\paragraph{Reducing the impact of an incident}

An incident occurs if a challenge enabled by a risk occurs. The impact of an incident refers to the extent to which the network service is severed. From this definition, three potential levers to reduce the impact of an incident can be identified. First, the \textit{breadth of a challenge}, in other words, the number of components that are affected by a challenge, can be reduced. Second, the \textit{susceptibility to a risk}, in other words, the number of components sharing a risk, can be reduced. Third, given a risk and a challenge, their impact can be reduced.

Preventing all challenges from ever occurring is basically impossible. Challenges, ranging from technical malfunction to human error, can be reduced but are ultimately unavoidable. Moreover, a challenge-centric resilience strategy inherently relies on enumerating hypothetical challenge scenarios, which are inherently incomplete. By focusing on abstract risks, it is possible to proactively derive potential incidents and their impact from system knowledge. This is why we subsequently focus on reducing risk susceptibility and the impact on the service state.

A first step towards reducing the impact of incidents is to create risk profiles of every component. Subsequently, \ac{gsrg} can be identified. To prioritize which risk to address first, impact can be assessed using a worst-case estimate that assumes a potential challenge affects all components, yielding maximum breadth.

\subsection{Risk Taxonomy}

Risks arise from the properties of the components. Based on the nature of the properties, risks are classified into four categories: geography, property, dependency, and non-technical. Each category contains subcategories based on the mechanism by which challenges manifest as incidents. A single attribute, such as a subsystem or a protocol, can introduce multiple risks across multiple categories. However, one risk should always be classified into a single category, even if it always occurs with another risk. 

\begin{figure}
	\includegraphics[width=\linewidth]{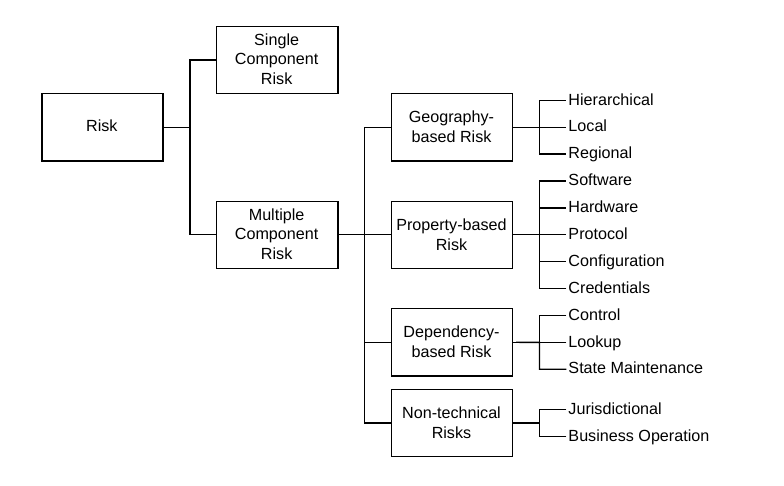}
	\caption{Classifications of risks posed to network components.}
	\label{fig:riskCatogories}
\end{figure}

\paragraph{Geography-based} risks arise from the (physical) location and reliance on geographically-bound infrastructure. We distinguish among three risk subtypes depending on geographic extent: hierarchical, local, and regional. 

\textit{Hierarchical} geographic risks arise from components being contained in other components. Examples include servers hosting multiple \ac{vm}s and cables carrying multiple logic connections. A typical challenge would be the failure of the containing component. 

\textit{Local} geographic risk arises from components being located right next to each other. Examples include cables in a single cable duct/strand, servers in the same rack, or even in the same data center. Typical challenges are construction work, cutting cables, fires, and power outages in data centers. Since infrastructure such as power, cooling, and water supply is organized geographically, it is classified as a geographic risk.

\textit{Regional} geographic risks arise from components being located in the same region. The size of such regions can vary from cities to entire world regions. Challenges affecting a region include earthquakes,  severe weather, floods, landslides, and warfare or terrorism. The possibility of large-scale power outages is also a regional risk.

\paragraph{Property-based} risks arise from technical properties internal to the component. Depending on the nature of the property, we distinguish among the subtypes: software, hardware, protocol, configuration, and credentials.

\textit{Software} property risks are introduced by all software running on one component, ranging from \ac{os}, via libraries, to application software. Software can contain bugs or security vulnerabilities that can be triggered or exploited by an external event. Such external events can range from atypical system behavior to configuration changes to malicious cyber attacks. Even though the trigger might be external, the underlying factor enabling such an incident is the component's internal software. 

\textit{Hardware} property risks are introduced by the presence of hardware parts. Hardware parts from the same production batch, same design, or produced at the same factory can contain the same (latent) manufacturing defects. Such defects can make all components that share this part more likely to fail within a certain time frame or, theoretically, make them susceptible to the same event that triggers a fault. 

\textit{Protocol} property risks arise from common protocol standards and shared design decisions. These decisions can be shared across diverse implementations. Reasons for the existence of protocol and design flaws include changing requirements, environments, or usage outside the originally intended scope.

\textit{Configuration} property risks are introduced by shared configurations. Faulty configurations, distributed to multiple components simultaneously, can cause these components to behave in unintended ways. Faulty configurations can either degrade the network's service or trigger latent bugs in software. Even though the challenge of a faulty configuration update is posed from outside the component itself, once deployed, the configuration is an internal property of the component.

\textit{Credential} property risks are introduced by credentials, like certificates and keys. Certificates and keys can expire, leaving the component inaccessible or unmanageable. Such credentials, once deployed, are internal to the component and can, without an external trigger, expire. However, external events, such as certificate revocation or a root certificate's expiration, can also render certificates invalid. If, in addition to component internal validation, external lookup and validation, such as \ac{ocsp}, are used, this constitutes an additional dependency.

\paragraph{Dependency-based} risks arise from technical dependencies between components and external services. These dependencies are explicit in that they target specific services running on a different component inside the network. In distributed data exchange based on decentralized routing, the exchange of \ac{bgp} announcements, as well as configuration and software updates, does not count as external dependencies, since these are not specific external services but rather distributed information exchanges. Infrastructure, such as power supply, lies outside the network and is therefore also not part of the dependency risks category. 

Challenges enabled by dependency risks come in three modes that imply different countermeasures: the outage of the required service, the loss of connectivity to the required service due to a problem in the network path, and incorrect information sent by the required service. The risk subtypes are classified by the nature of the required service: control, lookup, and state maintenance.

\textit{Control} dependency risk arises from the reliance on external computation, control, and management functions. In this case, a component itself is not capable of performing these (essential) tasks and requires an external service to do so. Requests can travel in both directions, and the impact of a service failure is immediate. Examples include the data plane's reliance on the controller in \ac{sdn} and on \ac{vnf} in mobile networks. 

\textit{Lookup} dependency risks arise from a component requiring an external lookup service. Requests are always sent from the component to the service, and the impact of a failure to reach the service can be immediate. However, the triggering conditions of such a lookup request might be internal to the component, and the timing of such requests might be intransparent. Examples of such dependencies include \ac{dns}, \ac{dhcp}, and \ac{ocsp}. 

\textit{State maintenance} dependency risks arise from the reliance on external services to maintain a proper internal system state. The impact of an unresponsive service might not be immediate, but rather slowly degrade the internal system state. Requests typically only come from the component. Examples of such dependencies include reliance on external time sources via \ac{ntp} and license validation. 

\paragraph{Non-technical} risks arise from external non-technical dependencies and component properties that directly or indirectly affect the components. In contrast to the previous risk types, these risks are legal or organizational and are not associated with the component's technical aspects. The subtypes are classified along the boundary between governments and (private) companies: jurisdictional and business operations.

\textit{Jurisdictional} non-technical risks arise from potential government or legal actions against an organization. These can be imposed by the jurisdiction where the component is physically located (government-ordered internet shutdowns) or can depend on the jurisdiction under which the operating organization falls, even if the equipment is not located within their territories.

\textit{Business operation} non-technical risks arise from risks with business operations, economics, and service provider operations. Examples of potential challenges include bankruptcy, \ac{ma}, unfulfilled service contracts, and workforce shortages. Ownership often determines legal subjectivity; however, it is not the only determinant, as discussed above.

\subsection{Scopes}

When analyzing risks and their impact on resilience, it is helpful to classify different network services (from connectivity to application) into different scopes. This model should enable the analysis of incidents regarding their impact, as well as enabling providers and customers to effectively communicate (implicit) assumptions and expectations about the service.

In parallel to the NIST service model \cite{ref:NIST-Cloud} and extending the ITU-T stratum concept \cite{ref:ITU-T-Y}, we adopt a three-scope classification of communication network services. The \textit{connectivity scope} encompasses all physical and logical components required to transport packets between endpoints, including the data and control planes of \ac{sdn} architectures. The \textit{infrastructure scope} encompasses shared enabling services consumed independently by many applications and, in modern networks, by the control planes of connectivity providers, including \ac{dns}, \ac{ntp}, \ac{ca}, \ac{cdn}s, and cloud \ac{iaas} and \ac{paas} platforms. The \textit{application scope} encompasses end-user and business-facing services whose value is specific to a defined purpose (including internal business-logic APIs that do not serve as general-purpose infrastructure), as defined by the NIST \ac{saas} model. 

The scope membership can be defined from two perspectives: the provider's and the customer's. From the provider's perspective, membership criteria include delivering connectivity, shared enabling capabilities, or user-facing application value. From the customer's perspective, the intent is to use connectivity, shared infrastructure, or applications. If these two perspectives are not aligned, this can indicate potential problems in resilience planning.  In the following, we take the perspective of a customer. 

\FloatBarrier
\section{Case study of real-world outages}\label{sec:case-study}

This section presents a collection of real-world, large-scale outages that demonstrate how the previously discussed risk can enable outages. The case study is organized according to the presented taxonomy and concludes with a summary of the common risks.

\subsection{Methodology}

While other studies use information extracted from operator mailing lists \cite{ref:banerjee-2015}, anecdotal reports \cite{ref:bailis-2014}, or have access to internal post-mortems \cite{ref:govindan-2016, ref:choi-2007, ref:gonzales-2010, ref:markopoulou-2004, ref:turner-2010}, we explicitly use only publicly available information. In addition to systematically analyzing government reports and provider status logs from AWS, Google, Cloudflare, and Meta, we reviewed Field Notices from equipment vendors such as Cisco. Furthermore, we explicitly searched for large-scale outages that potentially involved shared risk, using Google Search, Claude, and Gemini, all of which have web search capabilities.  We used search queries and prompts to explicitly look for incidents in the four categories.

We read through all the discovered reports and news articles, validated them, and manually classified them. Additionally, we examined incidents that have already been discussed in the academic literature.

This approach lets us focus on high-impact incidents, enabling us to understand and prevent them, which significantly improves resilience. 

It is important to highlight that the occurrence and frequency of specific vendors, network providers, or other company names do not indicate or imply any information about their reliability or quality of service.

During incident collection, we omitted all reports of scheduled maintenance and single-cable failures. We also omitted all incident reports that lacked sufficient information to draw conclusions or that focused primarily on the application scope. We furthermore omitted incidents that we could not verify with primary or additional sources. This case study does not try to be complete.

\subsection{Geographic-based risk}

\begin{table*}[]
	\centering
	\begin{tabular}{|p{1.5cm}|p{1.5cm}|p{1.75cm}|p{4cm}|p{4cm}|p{1cm}|}
		\hline
		Category & Date & Location & Risk Description & Challenge Description & Sources \\ \hline
		
		Local & 2001-07-18 & Howard Street Tunnel & Cables running through the same tunnel & Fire caused by a freight train derailment & \cite{sterbenz-2010}, \cite{ref:baltimore-tunnel-fire-2001} \\ \hline
		Local & 2018-04-09 & DE-CIX & Network equipment and internal systems located at one datacenter & Power outage & \cite{ref:decix-2018} \\ \hline
		Local & 2021-03-10 & Strasbourg & Equipment in datacenter & Fire caused by Power Supply & \cite{ref:ovhclouid-2021} \\ \hline
		Local & 2020-12-25 & Nashville & Equipment in datacenter & Car bomb & \cite{ref:nashville-2020} \\ \hline
		Local, Regional& 2008-01-30 & Mediter- ranean sea & Multiple undersea cable on ship route & Dragging anchor that damaged cables & \cite{ref:mediterranean-see-2008} \\ \hline
		Local, Regional & 2024-03-04 & Red Sea & Multiple undersea cable on ship route & Likely dragging anchor or terrorism that damaged cables & \cite{ref:red-sea-2024} \\ \hline
		Local, Regional & 2025-09-06 & Red Sea & Multiple undersea cable on ship route & Likely dragging anchor or terrorism damaged cables & \cite{ref:red-sea-2025} \\ \hline
		Regional & 2011-03-11 & Japan & Network equipment in earthquake prone area & Earthquake & \cite{ref:cho-2011} \\ \hline
		Regional & 2006-12-26 & Taiwan & Multiple undersea cables in same area & Earthquake and subsequent land slide & \cite{ref:taiwan-2006} \\ \hline
		Regional & 2024-09-26 & South US & Network equipment in hurricane prone area & Hurricane causing power outages and land slides & \cite{ref-hurricane-helene-2024} \\ \hline
		Regional & 2026-01-03 & Germany, Berlin & Network equipment in the same neighborhood served by the same power line & Power outage due to an arson attack on power lines & \cite{ref:berlin-2026} \\ \hline

	\end{tabular}
	\caption{Examples of incidents enabled by geography-based risk}
\end{table*}

Geographic risks are most widely known and analyzed, and the number of reported incidents is enormous. Incidents enabled by geographic risk mostly affect the connectivity scope, while backup components and strategies largely prevent the spread to higher scopes, with some notable exceptions.

\paragraph{Hierarchical and local geographic risk}

While cable and link cuts are the main concern for cables, power outages or physical destruction of components are the major concerns for data centers and similar clusters of networking equipment. Especially for cables, the boundaries between multiple logic connections sharing a single cable (hierarchical) and multiple cables laid alongside each other are often blurred in reporting.

Incidents in which multiple cables are cut simultaneously are numerous \cite{ref:marysville-2022, ref:viasat-2021, ref:utha-2023, ref:iowa-2024}. 
One of the best-known examples of this pattern is the fire in the Howard Street Tunnel in Baltimore in 2001 \cite{sterbenz-2010, ref:baltimore-tunnel-fire-2001}, which disrupted Internet services across the entire US, even reaching the application scope. Even though backup cables and connections across multiple providers existed, many of them ran through the affected tunnel, making it a (hidden) single point of failure.

A slightly different pattern can be observed with undersea cables. Anchor dragging, rock slides, sabotage, warfare, and terrorist activity can cut one or more bundles of undersea cables, disrupting multiple logical connections. Connection loss can disconnect entire regions of the world or cause significant congestion on alternative paths. Examples include the cable cuts in the Mediterranean Sea in 2008 \cite{ref:mediterranean-see-2008}, in the Red Sea in 2024 \cite{ref:red-sea-2024} and 2025 \cite{ref:red-sea-2025}, a simultaneous cut of four cables off the coast of Africa in 2024 \cite{ref:africa-2024}, as well as multiple fiber cuts in the Baltic sea 2024 \cite{ref:baltic-sea-2024}.

Local power outages create another geography-based risk pattern. In this case, a data center loses power and backup power, shutting down all the network equipment. Multiple examples demonstrate that not all incidents can be prevented. Examples include the power outage at a DE-CIX data center in 2018 \cite{ref:decix-2018}, which impacted customer traffic as well as internal systems, a power outage at a Cloudflare data center in 2018 \cite{ref:cloudflare-2023}, which caused a failure chain ultimately leading to a control-plane outage, as well as multiple outages of AWS data centers \cite{ref:aws-2016, ref:aws-2014, ref:aws-2013, ref:aws-2012}.

Other examples of data center outages include a fire at a Strasbourg data center in 2021, originating in the power supply \cite{ref:ovhclouid-2021}, and an explosion caused by a car bomb in front of a Nashville data center in 2020 \cite{ref:nashville-2020}.

\paragraph{Regional geographic risk}

Typical challenges that affect entire regions include earthquakes, storms, and large-scale power outages. For earthquakes and storms, the typical pattern is that the event directly damages network infrastructure. Moreover, because of power outages caused by the event, other network equipment shuts down. However, most of the time, the breadth of the challenge does not affect all network components in the region exposed to the risk, resulting in an impact smaller than the maximum. Depending on the severity of the event, some connectivity remains. The recovery usually takes time and comes in two phases. First, an emergency recovery with quick fixes, backup power generators, microwave links, and satellite links. In a second stage, after power is restored, the damaged components are replaced, and normal operation is gradually restored. 

Examples of incidents that follow this pattern include the 2011 Japanese earthquake \cite{ref:cho-2011} and the earthquake in the Taiwan Strait that impacted undersea cables \cite{ref:taiwan-2006}. Examples of hurricanes that follow the same pattern are hurricane Helene \cite{ref-hurricane-helene-2024},  hurricane Michael \cite{ref-hurricane-michael-2018}, as well as hurricanes Harvey, Irma, Maria, and Nate \cite{ref-hurricane-harvey-2017}.

An example of how disaster preparation and quick responses can reduce the impact on communication infrastructure is the 5-day lasting power outage caused by an arson attack on power lines in Berlin in 2026 \cite{ref:berlin-2026}. Basic cell phone connectivity was quickly restored by backup power supply, quickly deployed backup generators, and reconfiguration of neighboring antennas. Exchange points and operational sites also continued to operate on backup power.

An example of how risk spans entire world regions is an Iranian news agency's claim that major tech companies' data centers in the region were considered enemy technical infrastructure \cite{ref:iran-war-2026-1}. Iranian drone attacks against AWS datacenters in the UAE, as well as an Oracle datacenter in Dubai \cite{ref:iran-war-2026} support this claim. These incidents demonstrate the necessity of global geo-redundancy.

\subsection{Property-based risk}

\begin{table*}[]
	\centering
	\begin{tabular}{|p{1.5cm}|p{1.5cm}|p{1.75cm}|p{4cm}|p{4cm}|p{1cm}|}
		\hline
		Category & Date & Vendor or Operator & Risk Description & Challenge Description & Sources \\ \hline
		Software & 2022-07-08 & Rogers & Core router with insufficient overload protection against routing information & Routing information overload, caused by misconfiguration in distribution routers&  \cite{ref:rogers-07-2022} \\ \hline
		Software & 2009-02-16 & Cisco & Bug in Cisco Router \ac{os} triggered reset when receiving AS-paths longer than 252 & Configuration problem leaked \ac{as} paths longer than 252 into global \ac{bgp} system & \cite{ref:AS-path-2009}, \cite{sterbenz-2010} \\ \hline
		Software & 2013-03-03 & Cloudflare \& Juniper & Software bug in Juniper's \ac{os} caused an error when referring to a rule that filtered packets larger than 999 Bytes & Distribution of new rule with a problematic filter configuration & \cite{ref:cloudflare-juniper-2013} \\ \hline
		Software & 2026-01-08 & Cisco & DNS resolver could not handle alternative orders of \ac{dns} answer sections & Cloudflare changing order of DNS answer sections & \cite{ref:cisco-cloudflare-2026} \\ \hline
		Hardware & 2017-02-02 & Intel Atom Clock & Devices with timer module containing latent defect & Manufacturing defect in timer module& \cite{ref:intel-clock-2017} \\ \hline
		Hardware & 2025-07-07 & Cisco & Devices with memory module containing latent defect & Manufacturing defect in memory module & \cite{ref:cisco-memory-2025}, \cite{ref:cisco-memory-2025-2} \\ \hline
		Protocol & 2008-02-24 & Pakistan Youtube Hijack & \ac{bgp} speaker without route origin verification & Introduction of wrong routes to YouTube into global \ac{bgp} &  \cite{ref:youtube-02-2008} \\ \hline
		Protocol & 2014-08-12 & 512k Day & Hardware and software implementations relying on the assumption that the number of routing entries does not exceed 512k entries & The number of prefixes grew larger than 512k & \cite{ref:512k-limit-2014} \\ \hline
		Software, Config & 2018-12-27 & Century-Link & Software bugs that allowed malformed packets to be forwarded; activated but unused management channel & Spontaneous generation of malformed packets; Packet storm & \cite{ref:centuryLink-2018} \\ \hline
		Config & 2024-02-22 & AT\&T & Devices were configured to shut down on propagation of misconfiguration & Placement of a misconfigured device into the network & \cite{ref:atandt-2024} \\ \hline
		Config & 2020-08-30 & Century-Link & Routers using the same FlowSpec config & Faulty FlowSpec rule & \cite{ref:CenturyLink-2020} \\ \hline
		Credentials&2022-08 & Cisco & Devices using a specific \ac{ssl} certificate for Smart Licensing and Smart Call Home & Root certificate expired and was not renewed & \cite{ref:cisco-aut-2022} \\ \hline
		Credentials&2023-12-31 & Palo Alto Networks & Firewalls and appliances running PAN-OS software using certificate& Certificate expired & \cite{ref:poal-alto-2023} \\ \hline
		Credentials &2011-06 & DigiNotar & All components (websites) using DigiNotar certificates & After a cyber attack all DigiNotar root certificates were revoked & \cite{ref:difiNotar-2011} \\ \hline
		
	\end{tabular}
	\caption{Example incidents enabled by property-based risk}
\end{table*}

For many of the outages we analyzed, the failure chains are more complex than those for geographically based failures, especially for risks stemming from protocol flaws and configuration problems. The failure of one group of components due to a property-based risk can lead to a dependency-based risk failure of others. The incidents presented here focus on the connectivity scope. However, property-based incidents are not limited to the connectivity scope. 

\paragraph{Software property risk}

Incidents involving software pro\-perty-based risks follow the pattern in which an external event triggers a latent software bug. One recent example of a software risk is the Cisco-Cloudflare DNS incident in January 2026 \cite{ref:cisco-cloudflare-2026}. The risk arose from the implementation of Cisco's DNS resolver running on switches that used Cloudflare's \textit{1.1.1.1} DNS. The DNS queries were used to resolve the addresses of management tasks such as time servers or smart license servers. The challenge stemmed from a configuration change that reordered the DNS answer fields in responses served by Cloudflare's DNS. Even though this configuration was within the specification, Cisco's DNS resolver software did not handle the change gracefully, causing the devices to enter reboot loops. The issue could only be resolved by Cloudflare rolling back the configuration change. The susceptibility and, subsequently, the impact could have been reduced by using a more diverse pool of DNS resolvers or by using a different DNS client implementation.

\paragraph{Hardware property risk}

Hardware-based property risks are often latent, meaning there are no large-scale simultaneous outages; rather, very expensive countermeasures are required within a certain timeframe to prevent the problem from becoming acute. One of the most notable examples is a manufacturing defect in an Intel timer module in 2017 \cite{ref:intel-clock-2017}, used by a diverse set of network equipment vendors. The root cause was a circuit failure due to oxide breakdown, halting the clock signal. The failure was characterized as a ticking time bomb with a mean time to failure of 18 months. Significant effort was required to replace the affected components before the devices failed, with Cisco alone set aside \$125 million to replace the affected parts. 
For all incidents in this category, the susceptibility could have been reduced by sourcing components from different production batches. 

\paragraph{Protocol property risk}

Protocol or shared design risks are usually shared across nearly all devices, regardless of vendor or software version. Prior to 2014, a common design decision was that routing tables would not exceed the 512k mark \cite{ref:512k-limit-2014}. This design decision was reflected in devices from multiple vendors in the size of their hardware lookup tables, the packet processing engine, and software table limits. The challenge was posed in August 2014, when the global number of routing prefixes exceeded 512k for the first time, leading to route instability and traffic drops. 

In 2008, a Pakistani provider announced a wrong route to YouTube that was more specific than the correct one \cite{ref:youtube-02-2008}. The route was accepted by networks worldwide, leading to traffic being blackholed. This incident was enabled by the lack of Route Origin Verification in \ac{bgp}, which is one of the known issues with \ac{bgp} \cite{ref:butler-2010}. The incident could have been prevented if the \ac{bgp} speakers pairing with one of the Pakistani networks had filtered the bogus route. 

\paragraph{Configuration property risk}

Many incidents involving shared configuration risks also involve a dependency-based risk, and the specific mechanism by which the challenge caused devices to deviate from their normal operation is less clear. The pattern usually follows along this line: a network operator issued a wrong configuration command, or a configuration/management command had an unintended side effect. This affected the entire network because the change propagated instantly. 

One example is the 2024 outage of AT\&T's mobile network \cite{ref:atandt-2024}. The network devices were configured to enter self-isolation mode to prevent the spread of misconfiguration. The self-isolation and consequent network shutdown were triggered by the placement of a misconfigured control element into the network. During recovery, another challenge occurred: a re-registration storm that overloaded the network and prolonged the outage. By using multiple configurations, the risk susceptibility could have been reduced and the breadth of the challenge narrowed by preventing the spread of the misconfiguration.

\paragraph{Credential property risk}

Reliance on certificates is another category of property-based risks. A Cisco incident in 2022 highlights complex inter-scope dependencies \cite{ref:cisco-aut-2022}. Cisco components rely on \ac{ssl} certificates to secure communication with external smart licensing and "Smart Call Home" management services, functions operating within the Infrastructure Scope. However, the root certificate required to validate these connections expired and was not renewed. As a consequence, secure transport layer connections (Connectivity Scope) could no longer be established. Consequently, the edge components could no longer check in with external licensing servers, causing license-dependent features to stop functioning after a 90-day grace period. This example underscores how an ignored property can prevent a state-maintenance dependency from being satisfied, ultimately causing components to deviate from their intended service state.

Revocation before the expected end of life can cause major disruptions, especially if the revoked certificates are root certificates, as the DigiNotar case in 2011 demonstrates \cite{ref:difiNotar-2011}. After a mishandled cyber incident, the Dutch government intervened and revoked DigiNotar's root certificate, which was used to sign the certificates of many websites. This impacted many websites and services on the application scope that used certificates issued by DigiNotar.

\subsection{Dependency-based risk}

\begin{table*}[]
	\centering
	\begin{tabular}{|p{1.5cm}|p{1.5cm}|p{1.75cm}|p{4cm}|p{4cm}|p{1cm}|}
		\hline	
		Category & Date & Operator & Risk Description & Challenge Description & Sources \\ \hline
		Control&2019-08-23 & AWS & Cooling system depended on management software & Failure of controller software & \cite{ref:aws-2019} \\ \hline
		Control&2019-06-02 & Google & Data plane components rely on controller & Maintenance descheduled controller jobs & \cite{ref:google-2020} \\ \hline
		Control&2023-11-02 & Cloudflare & Control plane components relying on not high-availability services hosted at one location  & Power outage & \cite{ref:cloudflare-2023} \\ \hline
		Control&2025-07-18 & Google & Data plane components rely on controller & Hardware upgrade caused controller partitioning, causing controller failures & \cite{ref:google-2025} \\ \hline
		Lookup&2017-03-08 & AT\&T VoLTE 911 & 911 call routing relied on information from third parties obtained over a gateway & Configuration failure disconnected the gateway & \cite{ref:atandt-2017} \\ \hline
		Lookup&2014-04-09 & Intrado 911 & Emergency call routing of multiple providers across seven US states & Counter in central call routing infrastructure reached hard limit & \cite{ref:intrado-2014} \\ \hline
		Lookup&2021-12-07 & AWS & Services relied on communication over internal network; \ac{dns} over internal network & Congestion in internal network due to software bug & \cite{ref:aws-2021} \\ \hline
		State, Lookup&2021-10-04 & Facebook & \ac{dns} configured to withdraw \ac{bgp} announcements upon connection loss to datacenters & Loss of connectivity to datacenters, due to backbone blackout & \cite{ref:facebook-2021} \\ \hline
		State&2026-07-08 & Telstra & Correct time required for certificate and authorization for validation & \ac{ntp} server propagated date in 2006 & \cite{ref:telstra-2026} \\ \hline
		State&2007-01 & San Diego & Cell Towers relying on GPS for time synchronization & US Navy Jamming GPS & \cite{ref:sanDiego-2007} \\ \hline
	\end{tabular}
	\caption{Example incidents enabled by dependency-based risk}
\end{table*}

Many dependency-based incidents are more complex, involving multiple steps in the failure chain. Many of these incidents follow the line that an unusual constellation of events occurred that had neither been tested nor considered before, and that exposed an unknown or, as declared, unimportant dependency. In many instances, fallback mechanisms, such as \ac{sdn} data-plane fail-open, also failed, highlighting that dependency-based risks are the least understood and least accounted for. 

\paragraph{Control dependency risk} 

If data plane components lose the connection to the controller, this can cause major disruptions, even if the data plane is configured to fail open. A notable example of a controller-based incident involving an \ac{sdn} occurred at Google in 2019 \cite{ref:google-2020}. Google hosts multiple controller instances for its network in two physical locations. Even though the data plane elements were configured to operate for a certain time without a connection to the controller, they cannot react to new routing-related network events. During maintenance, all jobs in a single physical location were descheduled, including all controller instances for another location. The data plane initially continued to operate; however, the descheduling of the controllers also led to \ac{bgp} route withdrawals that the data plane could no longer react to, causing parts of the network to come down.

\paragraph{Lookup dependency risk}

Issues with \ac{dns} are a major cause of incidents. Facebook's \ac{dns} nameservers (running at the edge of their network) were configured to require access to their data centers over the backbone. In 2021, the backbone became unavailable, posing a challenge for the \ac{dns} name servers  \cite{ref:facebook-2021}. Since the backbone was disconnected, the \ac{dns} consequently failed. Facebook's network management and debugging tools, as well as the physical security systems at the data centers, in turn relied on the \ac{dns} and backbone and therefore failed as well, significantly prolonging the incident. This incident shows how complex interdependence can make remediation difficult. The incident spans all three scopes. While originating at the connectivity scope, the consequent loss of dependencies in the infrastructure scope and the subsequent failure of services led to failures in the application scope.

Not only \ac{dns} is an important lookup service, as the two 911 outages \cite{ref:atandt-2017} and \cite{ref:intrado-2014} demonstrate. Dependencies on external services can also lead to major incidents if not properly accounted for. In the first case, the routing of 911 calls in the AT\&T network relied on a third-party lookup service. The gateway to the third-party provider was not classified as core infrastructure (within the connectivity scope). A configuration failure took both redundant gateway instances down, leaving the AT\&T network unable to route 911 calls. In the aftermath of the incident, the gateway was classified as core infrastructure, and additional measures were taken to deal with the dependency.

\paragraph{State Maintenance dependency risk}

An incident in 2007 in San Diego highlights how the loss of connectivity to a dependent service can affect network components \cite{ref:sanDiego-2007}. Cell towers relied on precise timing information via GPS for their operation. During an exercise, the US Navy accidentally jammed GPS signals in the harbor and downtown area, causing an outage of 150 cell towers, exemplifying the challenge of connection loss.

A 2026 incident at Telstra, on the other hand, was caused by a dependency on a service providing faulty information. Telstra's time servers reverted to a date in 2006, causing the entire network to go down as the faulty time was propagated, and certificate validations failed \cite{ref:telstra-2026}. 

\subsection{Non-technical}

\begin{table*}[]
	\centering
	\begin{tabular}{|p{1.5cm}|p{1.5cm}|p{1.75cm}|p{4cm}|p{4cm}|p{1cm}|}
		\hline
		Category & Date & Country or Operator & Risk Description & Challenge Description & Sources \\ \hline
		Jurisdiction & 2026-01-13 & Iran & Network connectivity and services & Government ordered total internet shutdown & \cite{ref:iran-internet-shutdown-2026} \\ \hline
		Jurisdiction & 2023-08 & Iraq, Syria & Network connectivity and services& Government ordered shutdowns to prevent cheating in nation wide exams & \cite{ref:exams-2023} \\ \hline
		Jurisdiction & 2018-04 & Russia & Services using blocked \ac{ip} addresses (not limited to Telegram) & Russian government blocking \ac{ip} addresses to block access to Telegram &  \cite{ref:ipBlock-2011} \\ \hline
		Jurisdiction & 2026-07-20 & US & Domains using top-level domain under US jurisdiction & Domain seizure & \cite{ref:domainSeizure-2026} \\ \hline
		Business operation & 2001-03 & NorthPoint Communications Inc. & All equipment, access lines, and subscriber access operated by NorthPoint & Bankruptcy led to a total network shutdown & \cite{ref:NortPoint-2001} \\ \hline
		Business operation & 2013-09 & Nirvanix & All assets stored on Nirvanix cloud & Bankruptcy and shutdown of operation with only two weeks notice & \cite{ref:Nirvanix-2013, bartolini-2018} \\ \hline
	\end{tabular}
	\caption{Example incidents enabled by non-technical risks}
\end{table*}

\paragraph{Jurisdictional non-technical risk}

The Internet shutdown in Iran, starting in January 2026, is one example of jurisdictional risk \cite{ref:iran-internet-shutdown-2026}. A shutdown order (the challenge) was apparently issued multiple times amid mass protests. Other reasons for national shutdowns are elections and school exams. In 2023, NetBlocks reported multiple Internet shutdowns to prevent cheating during exams \cite{ref:exams-2023}. Examples include the August shutdown in Iraq and Syria. The pattern here is that national telecommunications providers restrict the reachability of some, or even all, Internet services. 

The example of domain seizures carried out by the US government (for example, in 2026 \cite{ref:domainSeizure-2026}) demonstrates that government actions can also affect areas outside its territory. When seizing a domain, the top-level domain registry is forced to redirect domain names to a government page stating that the domain is seized, effectively blocking access to the website.

\paragraph{Business operation non-technical risk}

When it comes to business operations, the primary risk is financial. A typical scenario is that a provider enters bankruptcy. In such cases, creditors' financial interests are often prioritized over the continuation of operations. In 2001, the bankruptcy of NorthPoint Communications Inc., a high-speed internet provider for residential and small-business subscribers, led to the full shutdown of its network, leaving its subscribers without internet access \cite{ref:NortPoint-2001}. In 2013, the bankruptcy of the cloud storage provider Nirvanix (infrastructure scope) forced its customers to transfer their assets to other platforms within two weeks \cite{ref:Nirvanix-2013, bartolini-2018}. Not all succeeded. 

In other cases, such as the bankruptcy and subsequent acquisition of WorldCom, operations continued due to intervention by the \ac{fcc} \cite{akhigbe-2005}.

\subsection{Summary}

\begin{table*}[]
	\centering
	\begin{tabular}{|c|c|p{6.5cm}|p{6.5cm}|}
		\hline
		& Risk Type & Risk introducing property & Possible information sources  \\ \hline
		\multirow{3}{*}[-10pt]{\rotatebox[origin=c]{90}{\textbf{Geography}}}
		&\textit{Hierarchical} & \begin{itemize}[nosep]
			\item Logical connections over physical cables
			\item VM running on a server
		\end{itemize}& \begin{itemize}[nosep]
			\item VM deployment management tools
			\item Cable and connection plans
			\item Network inventory databases
		\end{itemize}\\ \cline{2-4}
		&\textit{Local} & \begin{itemize}[nosep]
			\item Cables in the same duct/ strand
			\item Equipment in the same data center
			\item Cables crossing the same bridge
			\item Cable in the same tunnel
		\end{itemize}& \begin{itemize}[nosep]
			\item Cable plans
			\item Location data from inventory databases
			\item (Local) power/ water distribution plans
		\end{itemize} \\ \cline{2-4}
		&\textit{Regional} & \begin{itemize}[nosep]
			\item Power grid zones
			\item Earthquake-prone area
			\item Severe weather-prone area
			\item Area susceptible to flooding
			\item War zones and zones of political and social unrest
		\end{itemize}& \begin{itemize}[nosep]
			\item Location data from inventory databases
			\item Geographic and seismographic data
			\item (Historic) weather data 
			\item News (archives)
		\end{itemize}  \\ \hline
		\multirow{5}{*}{\rotatebox[origin=c]{90}{\textbf{Property}}}
		&\textit{Software} & \begin{itemize}[nosep]
			\item \ac{os}
			\item Software libraries
			\item Application software
			\item Software components
		\end{itemize}& \begin{itemize}[nosep]
			\item Inventory management
			\item \ac{cmdb}
			\item Product specification and technical documentation
			\item Open-source code repositories (and their dependencies)
		\end{itemize} \\  \cline{2-4}
		&\textit{Hardware} & \begin{itemize}[nosep]
			\item Manufacturer
			\item Manufacturing batch
			\item Parts
		\end{itemize} &\begin{itemize}[nosep]
			\item Inventory management
			\item Part numbers
			\item MAC addresses
			\item Bills and Supplier Contracts
		\end{itemize}  \\  \cline{2-4}
		&\textit{Protocol} & \begin{itemize}[nosep]
			\item (Running) protocols
			\item Hardware designs
			\item Software designs
			\item Specifications
		\end{itemize}&  \begin{itemize}[nosep]
			\item Standards
			\item RFCs
			\item Design documents and Specifications
			\item Technical documentation
		\end{itemize} \\  \cline{2-4}
		&\textit{Configuration} & \begin{itemize}[nosep]
			\item Configurations
		\end{itemize}&  \begin{itemize}[nosep]
			\item \ac{cmdb}
			\item Configuration storage
			\item Configuration documentation
		\end{itemize}\\  \cline{2-4}
		&\textit{Credentials} & \begin{itemize}[nosep]
			\item Keys
			\item Certificates
			\item Credentials
		\end{itemize} &  \begin{itemize}[nosep]
			\item Credential/ key management
			\item Key and credential storage
		\end{itemize}\\ \hline
		 \multirow{3}{*}[-10pt]{\rotatebox[origin=c]{90}{\textbf{Dependency}}}
		&\textit{Control} &  \begin{itemize}[nosep]
			\item \ac{sdn} Controller
			\item \ac{vnf}
			\item Controller dependencies
		\end{itemize} &  \begin{itemize}[nosep]
			\item Technical Documentation
			\item Specifications
			\item System designs
		\end{itemize}\\  \cline{2-4}
		&\textit{Lookup} & \begin{itemize}[nosep]
			\item \ac{dns}
			\item \ac{dhcp}
			\item \ac{ocsp}
			\item Lookup services
		\end{itemize}&  \begin{itemize}[nosep]
			\item Technical documentation
			\item Specifications
			\item System designs
		\end{itemize}\\  \cline{2-4}
		&\textit{State Maintenance} & \begin{itemize}[nosep]
			\item Time (\ac{ntp})
			\item License management
		\end{itemize}&  \begin{itemize}[nosep]
			\item Technical documentation
			\item OS dependencies
		\end{itemize}\\ \hline
		\multirow{2}{*}[-10pt]{\rotatebox[origin=c]{90}{\textbf{Non-technical} }}
		&\textit{Jurisdictional} & \begin{itemize}[nosep]
			\item Nationality of owner/ operator organization
			\item Legislation
			\item Law enforcement
			\item Security agencies
		\end{itemize} & \begin{itemize}[nosep]
			\item Ownership
			\item \ac{sla}
			\item (Service) Contracts
			\item Cooperation registry
		\end{itemize} \\  \cline{2-4}
		&\textit{Business operation} & \begin{itemize}[nosep]
			\item Financial 
			\item Business operation
			\item M\&A
			\item Service provider
			\item Workforce shortage
		\end{itemize}
		&  \begin{itemize}[nosep]
			\item Ownership
			\item \ac{sla}
			\item (Service) Contracts
			\item Cooperation registry
		\end{itemize}\\ \hline
		
	\end{tabular}	
	\caption{Risk introducing factors and information sources}
	\label{tab:checklist}
\end{table*}

In \autoref{tab:checklist}, we summarize the case study findings by listing potential properties that we identified as introducing risks. 

The information required to identify risks can be obtained from network inventory systems such as Netbox\footnote{https://netboxlabs.com/} and Infrahub\footnote{https://opsmill.com/}, wiring and cabling plans, technical documentation, or elaborate network models such as Google's MALT \cite{ref:mogul-2020}. For inter-stakeholder information exchange, existing solutions such as the Resource Reservation Protocol - Traffic Engineering (RSVP-TE) extension for collecting \ac{srlg} information \cite{ref:rfc8001-2017} or extended \ac{sla} can be used. 

\section{Literature review}\label{sec:literature-review}

\begin{table*}[]
	\centering
	\begin{tabular}{|c|c|p{6.5cm}|p{6.5cm}|}
		\hline
		& Risk Type & Reduce size of \ac{gsrg} & Reduce impact  \\ \hline
		\multirow{3}{*}[-10pt]{\rotatebox[origin=c]{90}{\textbf{Geography}}}
		&\textit{Hierarchical} & \begin{itemize}[nosep]
			\item Mapping logic connections to undersea cables \cite{ref:ramanathan-2023, ref:ramanathan-2024}
			\item RSVP-TE extension for collecting \ac{srlg} information \cite{ref:rfc8001-2017}. 
		\end{itemize}& \begin{itemize}[nosep]
			\item Diverse paths, protecting against physical link failures \cite{ref:crochat-2000, ref:parandehgheibi-2014, ref:coudert-2006}
			\item Reliable connections in multi-layer networks \cite{ref:coudert-2008}
			\item Protection against \ac{srlg} and physical node failures using ILP \cite{ref:todimala-2004} 
		\end{itemize}\\  \cline{2-4}
		&\textit{Local} & \begin{itemize}[nosep]
			\item Alternative site connections \cite{resileinceStrategy-2022} 
			\item RSVP-TE extension for collecting \ac{srlg} information \cite{ref:rfc8001-2017} 
			\item Diverse topologies and paths \cite{sterbenz-2014}
		\end{itemize}&  \begin{itemize}[nosep]
			\item \ac{srlg} diverse routing \cite{ref:phung-2007}
			\item \ac{srrg} diverse routing \cite{ref:datta-2004}
		\end{itemize}\\  \cline{2-4}
		&\textit{Regional} & \begin{itemize}[nosep]
			\item Geo-diverse primary and backup path \cite{rak-2021, ref:huang-2010}
			\item Geo-redundancy of important components and equipment \cite{resileinceStrategy-2022} 
			\item Diverse topologies and paths \cite{sterbenz-2014}
			\item Distribute compute tasks to run geo-redundantly \cite{sterbenz-2013a}
		\end{itemize}&  \begin{itemize}[nosep]
			\item Backup capacity, reprovisioning, and capacity assignment \cite{ref:huang-2010}
			\item Maximizing diverse routing for \ac{psrlg} \cite{ref:lee-2010, ref:diaz-2012}
			\item (Disaster) area diverse routing \cite{ref:agarwal-2013, ref:wan-2025}.
			\item Proactive measures to imminent threats \cite{ref:izaddoost-2014, ref:mukherjee-2014, ref:izaddoost-2014}
			\item Disaster response planning and coordination \cite{ref:karaman-2026, ref:matracia-2022, resileinceStrategy-2022} 
			\item Geo-redundancy \cite{resileinceStrategy-2022} 
			\item Backups \cite{resileinceStrategy-2022} 
			\item Multi-path transport \cite{sterbenz-2014}
		\end{itemize}\\ \hline
		\multirow{5}{*}{\rotatebox[origin=c]{90}{\textbf{Property}}}
		&\textit{Software} & \begin{itemize}[nosep]
			\item N-version programming \cite{ref:baudry-2015, ref:avizienis-1985}
			\item Heterogeneous networking by reallocation and node mitigation \cite{ref:prieto-2022}
			\item (Software) Diversity \cite{ref:zhang-2016, ref:zhang-2001, sterbenz-2014}
			\item Optimal selection of diverse technologies \cite{ref:pietro-2019}
			\item Heterogeneous \ac{sdn} migration \cite{ref:pietro-2019-2}
			\item \ac{vnf} replacement for 0-Day attack mitigation \cite{ref:pietro-2025}
			\item Distribute compute tasks to run in multiple software environments \cite{sterbenz-2013a}
		\end{itemize}& \begin{itemize}[nosep]
			\item Heterogeneous networking by reallocation and node mitigation \cite{ref:prieto-2022}
			\item Diverse neighbors to prevent the spread of malware \cite{ref:odonnell-2004, ref:touhiduzzaman-2019}
			\item Optimal placement reducing impact of correlated outage \cite{ref:caballero-2008, ref:newell-2013, ref:abbas-2019, ref:prieto-2017, ref:pietro-2019, ref:ai-2018}
		\end{itemize} \\  \cline{2-4}
		&\textit{Hardware} & \begin{itemize}[nosep]
			\item Diverse hardware \cite{sterbenz-2013a} 
		\end{itemize} & \begin{itemize}[nosep]
			\item Network inventory management tools (like Netbox and Infrahub)
		\end{itemize}  \\  \cline{2-4}
		&\textit{Protocol} & \begin{itemize}[nosep]
			\item (Protocol) diversity \cite{ref:zhang-2001}
		\end{itemize}&  \\  \cline{2-4}
		&\textit{Configuration} & \begin{itemize}[nosep]
			\item Phased configuration rollout \cite{ref:zhuo-2016, ref:rudrabhatla-2020}
		\end{itemize}& \\  \cline{2-4}
		&\textit{Credentials} & \begin{itemize}[nosep]
			\item Key-lifecycle management (automation) \cite{bjorkqvist-2010, barker-2019, brockhaus-2025} 
		\end{itemize}& \\  \hline
		\multirow{3}{*}[-5pt]{\rotatebox[origin=c]{90}{\textbf{Dependency}}}
		&\textit{Control} & \begin{itemize}[nosep]
			\item Structural redundancy metric for \ac{vnf}s considering diversity \cite{ref:hassan-2026}
		\end{itemize}&  \begin{itemize}[nosep]
			\item OpenFlow fail-open \cite{ref:openflow}
			\item Resilient aware controller placement \cite{ref:zhang-2011, ref:hu-2014}
		\end{itemize}\\ \cline{2-4}
		&\textit{Lookup} & & \\  \cline{2-4}
		&\textit{State Maintenance} & & \\ \hline
		\multirow{2}{*}[-10pt]{\rotatebox[origin=c]{90}{\textbf{Non-technical} }}
		&\textit{Jurisdictional} & \begin{itemize}[nosep]
			\item Trust Domain-based routing (SCION) \cite{zhang-2011a}
			\item Digital sovereignty \cite{ref:digital-sovereigntly}
		\end{itemize}& \\  \cline{2-4}
		&\textit{Business operation} &\begin{itemize}[nosep]
			\item Multi-cloud \cite{imran-2020}
			\item Multi-path routing and multi-homing \cite{fujinoki-2011}
		\end{itemize} &  \begin{itemize}[nosep]
			\item Insurances to continue operations after bankruptcy for a limited time \cite{bartolini-2018}
			\item Regulation regarding asset access from liquidation mass \cite{bartolini-2018}
			\item Back-ups \cite{bartolini-2018}
			\item Software and mirroring escrow \cite{bartolini-2018, vandezande-2011}
		\end{itemize}\\ \hline
		
	\end{tabular}
	\caption{Countermeasures}
	\label{tab:countermeasures}
\end{table*}

This section reviews the scientific literature to \textit{(a)} determine if the identified risk types are described, modeled, and discussed in existing literature, and \textit{(b)} to identify possible mitigation strategies. The summarized results are presented in \autoref{tab:countermeasures}.

\subsection{Methodology}

The major problem we encountered was that, for many aspects covered in this case study, there seemed to be no commonly agreed-upon keywords. Many papers on failures related to protocols or technologies are only discoverable under the protocol's or technology's name, whereas broader terms like dependent failures and cascading failures mostly yield results outside the realm of communication networks. This is why following a strict formal literature review protocol was not feasible; instead, it is based on the literature we discovered over time using IEEE Explore, ACM Digital Library, and Google Scholar, enriched with more in-depth keyword, forward, and backward searches where possible. 

We included publications that describe mechanisms and modeling approaches for improving network resilience.
Explicitly, we included papers that feature resilience mechanisms in hardware, software, routing, distribution, redundancy, and legal or insurance.
Additionally, we added papers from related fields, such as cybersecurity and network management, where the proposed models and solutions could be applied in resilience contexts.
We considered publications up to August 2026.
We excluded publications that do not target, or cannot be used within, the connectivity scope of communication networks.

As a result, the presented literature does not claim to list all possible countermeasures or be complete in this regard. 

\subsection{Geographic-based risks}

Geography-based risks are widely discussed in academic literature.
Before deploying countermeasures, the risks and risk groups must be known, such as cables running through the same duct.
Hierarchical and local risks arise from connections running through a single cable or from cables located right next to each other. Detecting so-called \ac{srlg} can be challenging.

Ramanathan et al. address this issue by presenting a tool for mapping IP links to physical undersea cables to evaluate the impact of cable cuts \cite{ref:ramanathan-2023}. In \cite{ref:ramanathan-2024}, the authors expand the work to demonstrate the impact of disasters like earthquakes, hurricanes, sea level rises, and solar storms.
In the same line, \cite{ref:kandula-2005} introduces a tool to infer the cause of logic link failures based on the underlying physical topology.

While these tools aim to discover hierarchical risks, analyzing local shared risk is even more complicated, as information about the adjacency of cables lies outside the technology itself. However, \cite{ref:vaisman-2021, ref:larm-1986} presents an approach to model close cables and \cite{ref:iqbal-2016} present an approach for computationally discovering close cables. Such approaches, as well as the inter-layer communication about local shared risks, are supported by technical developments such as the RSVP-TE extension for collecting \ac{srlg} information \cite{ref:rfc8001-2017}. 

As strategies to reduce the impact of an \ac{srlg}-based incident, diverse routing \cite{ref:phung-2007, ref:crochat-2000, ref:parandehgheibi-2014, ref:coudert-2008} is proposed. In \cite{ref:coudert-2006} and \cite{ref:todimala-2004}, the notion of shared physical components is extended to nodes (\ac{srrg}), and \cite{ref:todimala-2004, ref:datta-2004} also consider nodes during diverse path computation. 
Geo-diverse routing can simultaneously reduce the size of \ac{gsrg} by distributing the "connectivity service" provided by links across multiple local and regional risks, as well as reduce the impact of a single failing link.

The modeling and analysis of various-shaped regional challenges and their associated risks are discussed in numerous publications. While most publications do not consider the component failure probability \cite{ref:rahnamay-2011, ref:neumayer-2008, ref:neumayer-2010, ref:neumayer-2011, ref:neumayer-2011-2, ref:agarwal-2010, ref:tapolcai-2017, ref:cetinkaya-2013}, other authors consider probabilistic groups, meaning that if a risk is triggered, the associated components only fail with certain probability \cite{ref:vass-2021}, or consider the probability that a risk is triggered \cite{ref:boettcher-2019, ref:agarwal-2013, janzen-2026}.

When it comes to mitigation strategies to reduce impact, various approaches are proposed. One proposed solution is to calculate backup and protection paths that do not cross the same failure region as the primary connection (risk-zone diverse paths) \cite{ref:agarwal-2013, ref:wan-2025, ref:neumayer-2011, ref:iqbal-2016, ref:neumayer-2011-2}. Another set of proposed solutions reacts to imminent threats, such as a storm forecast, and proactively moves services to other locations and provides backup paths \cite{ref:izaddoost-2014, ref:cetinkaya-2013, ref:mukherjee-2014}.

As a strategy paper from the German federal network agency \cite{resileinceStrategy-2022} highlights, the size of risk groups can be reduced by geo-redundancy, backups, alternative site connections, as well as organizational measures for a quick response.

Besides these technical approaches, there is a vast body of research on disaster response planning, the response phase, and post-disaster recovery. \cite{ref:karaman-2026} and \cite{ref:matracia-2022} are two example surveys that summarize the different approaches. These include the installation and preparation of special equipment, such as backup power and alternative communication paths; the use of Ad-Hoc networks, drones, and satellites; backup power during recovery; and strategies for long-term infrastructure rebuilding and recovery. Rak et al. \cite{rak-2021} survey literature on disaster preparation, modeling, and post-disaster recovery. While these approaches can mitigate the incident's impact, they do not focus on understanding correlated risks and do not aim at proactive resilience planning. They prepare for an incident rather than prevent it.

Some papers go even further by arguing for diversity across multiple dimensions, including topologies, paths, transport, media, and software. In \cite{sterbenz-2010}, Sterbenz et al. argue for multilevel redundancy and diversity, and in \cite{sterbenz-2013a}, they apply this principle to distribute compute tasks across diverse locations, software, and network stacks. 

\subsection{Property-based risks}

The idea that devices are more likely to fail together due to common properties is hinted at in \cite{ref:cholda-2013} and \cite{ref:nencioni-2017}.

The most common shared property between two components discussed in the literature is software. Two instances of the same software are vulnerable to the same failures and attacks \cite{ref:baudry-2015}. According to \cite{ref:avizienis-1985}, this idea dates back to 1834 and has led to the large field of software diversity and multiple-version software. One of the most prominent examples is the N-version programming technique, in which software with the same functionality is developed by different teams of engineers and is deployed simultaneously \cite{ref:baudry-2015}. 

It is commonly accepted that all software contains bugs and vulnerabilities. Yin et al. \cite{ref:yin-2010} present a study on bugs in open-source routing software, highlighting different types of bugs and their effects. 

Another study presented in \cite{ref:garcia-2013} examines vulnerabilities shared among different \ac{os}, showing that different \ac{os}es share only a few common vulnerabilities. The authors argue that a proper selection of \ac{os}es can increase survivability against attacks. Similar results are obtained by an analysis of \ac{cve} of SD-WAN operating systems in \cite{ref:prieto-2022}, especially for components from different vendors. 

Among others, \cite{ref:zhang-2001} and \cite{ref:zhang-2016} argue that network diversity is an important strategy for reducing the size of the \ac{gsrg}. Zhang et al. \cite{ref:zhang-2001} extend the concept of diversity beyond software to shared protocols, operating systems, service models, communication media, and routing mechanisms, arguing for diverse protocol stacks to mitigate flaws.

While diversity can reduce the size of risk groups, others focus on reducing impact by optimally assigning software (or components from different vendors when changing the software is impossible) to network locations. One group of researchers tries to reduce the spread of malware by creating networks with diverse neighbors. This research assumes that malware spreads from node to node using neighbor relations. Examples include \cite{ref:odonnell-2004, ref:touhiduzzaman-2019}.  

Other research seeks to minimize the impact of a successful attack or the failure of a single type of software or component by placing them so that the remaining network's connectivity is maximized. Examples include \cite{ref:caballero-2008, ref:newell-2013, ref:abbas-2019, ref:prieto-2017}. Expanding on their previous work, Prieto et al. in \cite{ref:pietro-2019} develop a three-step optimization process that first selects an optimal set of technologies, then determines the distribution of each technology, and lastly places these technologies on the network graph. In \cite{ref:pietro-2019-2}, Prieto et al. extend the idea of diverse placement to \ac{sdn} migration, and in \cite{ref:pietro-2025}, to \ac{vnf}s. Ai et al. \cite{ref:ai-2018} extend the placement by allowing multiple overlapping risk groups during placement. 

While this literature does not explicitly mention hardware batches as a common risk factor, the mitigation mechanisms described can also be applied to hardware batches. 

In general, two approaches exist to mitigate configuration-based incidents. One line of research aims to validate configuration inputs extensively before applying them, reducing the likelihood of the challenge. Krentsel et al. \cite{ref:krentsel-2024} argue that input to the \ac{sdn}-Controller must correctly reflect the network state, and in the preprint \cite{ref:krentsel-2026}, the authors propose a system to validate such input. Beckett et al. \cite{ref:backett-2017} use logic formulations to validate that a given configuration converges for a given network to the intended and valid stable state. Fogel et al. \cite{ref:fogler-2015} use the configuration to build a model of the data plane and test assumptions that must be fulfilled for proper functioning. 
The other line of research aims to minimize the number of affected components by rolling out the configuration in phases. Examples include \cite{ref:zhuo-2016} and \cite{ref:rudrabhatla-2020}.

When it comes to property-based risk, we did not find any sources that discuss credentials as a potential risk to resilience. However, there is some literature discussing the security aspects. The \ac{nist} published guidelines for Key-lifecycle management \cite{barker-2019}. Especially automated versions that build on top of the Certificate Management Protocol (CMP) \cite{brockhaus-2025} can help reduce risk by ensuring certificates stay up to date and do not become invalid without replacement. 

\subsection{Dependency-based failures}

For applications and web services (application scope), it is well understood that dependencies exist and can cause severe outages. To mention only a couple of examples \cite{ref:gunawi-2016} found in a study about outages of internet services, that 8\% of service failures are caused by failures of another service, and 15\% of service outages are caused by the network the service relies on. Similar results are found in a 2003 study of outages of three large web services \cite{ref:oppenheimer-2003}.

In the infrastructure scope, dependencies are also studied. In \cite{ref:kashaf-2020}, the direct and indirect dependence of websites on \ac{dns}, \ac{cdn}, and \ac{ca} is analyzed. They found that 89\% of the Alexa top-100K websites critically depend on third-party \ac{dns}, \ac{cdn}, or \ac{ca} providers in 2020. Moreover, 50\% to 70\% of these websites rely on one of the top three providers, demonstrating a high degree of centralization. Similar results are obtained by \cite{ref:habib-2025} and \cite{ref:kumar-2023}. Moreover, they highlight the varying degrees to which countries depend on providers located abroad. 

The importance of so-called sovereign and supporting functions for networks is discussed in \cite{ref:owen-2025}. The authors showed that dependencies on functions like \ac{dns}, \ac{dhcp}, \ac{ntp}, License Management, and Authentication were responsible for large-scale network outages in the past. The role of \ac{dns} is further investigated in \cite{ref:habib-2026}, which analyzes vulnerabilities of and caused by \ac{dns} in today's \ac{sdn} mobile systems. Even though these studies do not exclusively focus on the connectivity scope, they show the importance of lookup and state maintenance dependency-based risks. 

Kreutz et al. \cite{ref:kreutz-2013} analyze the vulnerabilities of the \ac{sdn} architecture compared to classical network architectures. The authors highlight the high dependence of the entire network on the central controller. Zhang et al. \cite{ref:zhang-2011} analyze the impact of link and switch failures in an \ac{sdn} network. It also lists the loss of connection to the controller as a separate failure scenario and assumes that the corresponding switch can be treated as failed. The authors propose an approach to optimize controller placement to minimize the likelihood of connectivity loss between switches and controllers. Another controller placement strategy is proposed in \cite{ref:hu-2014}. Besides these works, the OpenFlow standard already incorporates mechanisms for switches to revert to standard Ethernet switching in case of connection loss to the controller \cite{ref:openflow}.

Examples of \ac{sdn} architectures that also utilize \ac{vnf} are mobile networks. 
However, as Khaloopour et al. \cite{ref:khaloopour-2024} note, the interdependencies introduced by such architectures make mobile networks (such as 6G) susceptible to cascading failures. They argue that beyond redundancy, diversity of network components is needed to deal with dependent failures.
In a preprint, Hassan et al. \cite{ref:hassan-2026} adopt a degeneracy-aware view of resilience, in which robustness depends on the availability of alternatives that deliver the same function but are realized differently. They argue that in virtualized networks, replicas often share properties and dependencies. As a result, replica count alone can overestimate resilience unless the redundant components are also structurally diverse.

In the realm of state maintenance, we found technical documentation highlighting that some devices utilizing Cisco Smart Licensing \cite{ref:cisco-licence} revert to basic functionality or shut down entirely when they are unable to establish a connection to a license server within 90 days \cite{ref:cisco-licence-2, ref:cisco-aut-2022}.

Attacks on cryptography used for device access and communication with the controller that manipulate system time are described in \cite{ref:malhotra-2016} and \cite{ref:malhotra-2015}. By manipulating \ac{ntp}, components can treat certificates and keys as invalid. Even though these are examples from cybersecurity, they highlight potential risks associated with state maintenance.

Many of these state maintenance functions also require lookup services like \ac{dns} to function properly. For example, the proper communication of the device and the license server also requires \ac{dns} \cite{ref:cisco-dns}. 

\subsection{Non-technical risks}

National sovereignty regarding dependencies in digital infrastructure is gaining political traction \cite{ref:digital-sovereigntly}. The global internet relies heavily on US-based hyperscalers, hosting providers, and \ac{dns} root servers, leaving global connectivity highly vulnerable to single legal jurisdictions \cite{ref:kashaf-2020, ref:fontugne-2018, ref:habib-2025}. A 2026 industry report suggests that 71\% of the companies surveyed in Germany are dependent on US cloud providers \cite{ref:geffert-2026}. This introduces jurisdictional dependencies at the infrastructure and application scope. The US CLOUD Act \cite{ref:cloud-act} allows the US government to access data hosted by providers with US ownership, regardless of where the data is located, highlighting that jurisdictional influence extends beyond physical territory. While these studies mostly focus on the application and infrastructure scope, \cite{douzet-2020} sheds light on the fact that internet routing is subject to political decisions. The authors measure the connectivity of Ukrainian and Russian \ac{as}es during the Crimea crisis, showing how connectivity changes in the course of the conflict. 

While the problem is widely discussed, we did not find a large body of research describing solutions. In addition to onshoring efforts for digital sovereignty, we identified trust domain-based routing \cite{zhang-2011a} as a possible risk-reducing strategy. The idea is to route only through trusted networks, reducing dependence on untrusted ones. 

Other approaches are more tailored to business operational risks but can also be applied to mitigate jurisdictional risks. Approaches to reduce risk at the infrastructure and application scopes include multi-cloud \cite{imran-2020}, and at the connectivity scope, multi-homing and multi-path routing \cite{fujinoki-2011}. When it comes to reducing the impact of a risk \cite{bartolini-2018} discusses insurance, regulatory, backup, and escrow approaches. 

\FloatBarrier

\section{Discussion}\label{sec:discussion}

In this section, we briefly discuss the findings from \autoref{sec:case-study} and \autoref{sec:literature-review} and structure them by risk type. As a recurring theme across many incidents and risk types, we identified a lack of transparency or information regarding shared properties and dependencies. 

\textit{Geographical risks} have been extensively studied in the existing academic literature.
In the case study, we show that \textit{hierarchical and local geographic risks} typically affect all components in the \ac{gsrg}, whereas \textit{regional geographic risks} often affect only a subset of the components. This is due to the nature of the challenges. For example, while construction work usually cuts all cables in a bundle, a hurricane might not affect components that are sufficiently shielded. While a multitude of challenges and risks exist, they are well covered in the existing scientific literature.

Although mitigation approaches mostly focus on reducing the impact of an incident, reducing the risk group size essentially means distributing equipment across more geographically diverse locations. Moreover, mitigation approaches such as planning for fast failover and response plans exist to address inevitable challenges. Among the open research questions are how to overcome the lack of transparency across layers and the difficulty of incorporating additional geographic information. 

\textit{Software property-based risks} can cause large-scale distributed outages upon the occurrence of a specific triggering event. Mitigation approaches focus on software diversity and strategic component placement. \textit{Hardware property-based risks} do not lead to simultaneous large-scale outages, but can require very costly and time-sensitive repairs or component exchanges, sometimes spanning multiple vendors. While countermeasures similar to those for software can be deployed, and inventory management can help mitigate such incidents, we did not find any explicit solutions, except for diversification. \textit{Protocol property-based risks} affect components globally from many different networks and are triggered simultaneously by specific events. As for \textit{configuration property-based risks}, which can often lead to failures of entire networks due to a configuration error, mitigation efforts mostly focus on preventing challenges. Such incidents are sometimes made worse by software bugs that interact poorly with configuration changes. \textit{Credential property-based risks} arise from certificate expiration or root certificate revocation, rendering devices inaccessible or preventing connections required by dependencies. Solutions could be found by implementing automated key lifecycle management.

\textit{Dependency-based risks} often interact with property-based risks. For \textit{control dependency-based incidents}, controller failure or a connection loss causes the data plane components to fail. Fail-open or backup systems might also fail due to side effects or further unknown dependencies. Countermeasures like resilience-aware placement are discussed, and a recent preprint \cite{ref:hassan-2026} suggests that this problem is gaining traction. \textit{Lookup services} are often used by state maintenance services or can be required due to an external event. A failure in the lookup can cause an immediate failure, while a problem in state maintenance can cause the state to degenerate slowly, creating hard-to-debug failures over time. We identified three challenge modes: failure of the dependent service, failure to connect to it, and faulty information from it. However, we did not find any countermeasures that explicitly target these dependency-based risks. In particular, we were unable to find a large-scale picture that allows for the study of the interactions among different dependencies and their interactions with property- and geography-based risks.

\textit{Non-technical risks} are introduced by jurisdictional and business operations. The presented incidents highlight that jurisdictional influences extend across countries' territories, and the extent of the risk is largely determined by the decisions of the involved decision-makers. However, a range of technical and non-technical countermeasures exists to mitigate incidents or at least soften the financial consequences.

\section{Conclusion}

This paper presents a novel view on communication network resilience by focusing on shared risks.  We propose a taxonomy of risks, distinguishing among geography-based, property-based, dependency-based, and non-technical risks. Through a case study of real-world, large-scale outages, we demonstrate that risk shared among multiple components is a driving factor in outages. Furthermore, we argue that such a risk-based approach, which utilizes system knowledge, can serve as a cornerstone for proactive resilience planning. By reviewing scientific literature and technical documentation through this lens, we identified proactive countermeasures for the previously identified risk types. However, we also identified significant gaps, particularly in certain property- and dependency-based risks. 
Furthermore, we identified a lack of transparency regarding shared properties and dependencies as a major challenge to proactive resilience measures. 
Future research should address these research gaps and increase the transparency of shared risks. 

\FloatBarrier

\section*{Acknowledgment}

We would like to thank all discussion partners, inside and outside of academia, who delivered valuable insights and feedback, many of whom requested to stay anonymous. 

This research is part of the project Mastering Offloading and Correlated Failures for Resilient CommunicAtion Networks (MOCCA) as part of the DFG priority program Resilient Worlds.

Funding: This work was supported by the Deutsche Forschungsgemeinschaft (DFG, German Research Foundation) under grant 503231190 and the
Federal Ministry of Research, Technology and Space of Germany in the project “Open6GHub+” (grant number: 16KIS2407).

\section*{CRediT authorship contribution statement}

\textbf{Jonas Schoenen:} Writing - review \& editing, Writing - original draft, Conceptualization, Investigation
\textbf{Tobias Meuser:} Writing - review \& editing, Conceptualization, Supervision
\textbf{Michael Menth:} Writing - review \& editing, Supervision, Funding acquisition
\textbf{Björn Scheuermann:} Writing - review \& editing, Supervision, Funding acquisition

\section*{Declaration of competing interest}

The authors declare that they have no known competing financial interests or personal relationships that could have appeared to influence the work reported in this paper.

\printcredits

\bibliographystyle{IEEEtran}

\bibliography{references}

\end{document}